\documentclass[11pt,onecolumn]{article}

\usepackage{microtype}
\usepackage{bm} 
\usepackage{booktabs}
\usepackage{float}
\usepackage{graphicx} 
\usepackage{tabularx}
\usepackage[a4paper,margin=2.5cm]{geometry}
\usepackage[utf8]{inputenc}
\usepackage[T1]{fontenc}
\usepackage{amsmath,amssymb}
\usepackage{algorithm} 
\usepackage{algpseudocode}
\usepackage{multirow}
\usepackage[dvipsnames]{xcolor}
\usepackage{csquotes}
\usepackage[style=numeric-comp,
backend=biber,
giveninits=true,
maxcitenames=2,
mincitenames=1,
sorting=none,
natbib=true 
]{biblatex}
\newcommand{\citeayn}[1]{\citeauthor{#1} (\citeyear{#1})~\cite{#1}}

\DefineBibliographyStrings{english}{%
	andothers = {\emph{et al\adddot}},
}
 
\usepackage[font=small,labelfont=bf]{caption}

\usepackage[
colorlinks=true,
linkcolor=MidnightBlue,
citecolor=MidnightBlue,
urlcolor=MidnightBlue
]{hyperref}
\usepackage{authblk} 

\title{On the fractal nature of forest interfaces}

\author[]{Sebastian Medina-Vazquez$^{1}$}
\author[]{Octavio Miramontes$^{1*}$}
\affil[]{$^{1}$Departamento de Sistemas Complejos, Instituto de F{\'i}sica,\\ Universidad Nacional Autonoma de Mexico,\\ Ciudad de Mexico, CP 04510, Mexico\\
$^{*}$Correspondence author}

\date{\today}
\begin{document}
\maketitle

\section*{Abstract}
Assessing the fractal nature of tropical forests poses challenges. Most studies evaluate the box-counting dimension of the canopy gaps (the fractal object) but not the fractal dimension of the forest coverage interface with the gaps (the complementary set) on aerial images. The main problem is that the fractal dimension of the complementary set tends to the spatial Euclidean dimension. Here we address this limitation by presenting a unified framework that integrates current methods for evaluating multifractality, lacunarity, and fragmentation metrics. For this, we analyze imagery from three neotropical forest regions with distinct logging histories: Terminos Lagoon (TL) and Calakmul Biosphere Reserve (CM) in Mexico, and Búzios (BB) in Brazil. 
This framework provides quantitative tools for better evaluating the fractality of a forest coverage. 

\vspace{5mm}
 \textbf{Keywords:} Multifractal spectrum, canopy interface, forest fragmentation, complementary set, fractal forests.

\section{Introduction}

Natural structures such as soil textures, vegetation patterns, and the distribution of gaps in tropical forests often exhibit attributes that remain invariant across multiple scales of observation. Consequently, the concepts of self-similarity and fractals are commonly used to characterize their spatial properties. Applications of such concepts extend to diverse disciplines such as geology, economics, and physics, but also to biology and ecological sciences \cite{MAN83, sole1995rainforests, sole2005gap, peptenatu2023new}. The idea of describing natural phenomena and complex geometry using fractals and scaling laws is not new; these concepts have been widely used and documented for decades, as illustrated by the example regarding the length of coastlines \cite{vulpiani2014lewis, mandelbrot1967long}; the study of porous surfaces in materials science \cite{brachotte1996use,crawford1996heterogeneity, dathe2005relationship} and disordered systems \cite{bunde2012fractals, havlin1987diffusion}.

Our motivation for this study is the fact that most analysis of the spatial complexity of a forest
is addressed by exploring the fractal nature of forest gaps. However, there exists an extended 
literature where landscapes for studying animal foraging and movements are based on non-homogeneous, fragmented landscapes that are compatible with scale-free fractals \cite{tremblay2007fractal, bascompte1997fractals, with1999movement, miramontes2012effects, wosniack2015robustness}. Then, in models of organisms exploring their surroundings, a fractal
set of patches is not appropriate at all because organisms may be moving and foraging in the forest coverage rather than in some
empty spaces between them, that is, the gaps. With the present analysis, we revisit a methodology for quantifying the fractal
nature of the forest coverage interface with the gaps and use it for characterizing the complexity of
tropical forests that were, in the past, subjected to intensive selective deforestation when natural ink-woods were a valuable resource for international commerce between the new and the old world \cite{ortiz2019hematoxylin,campos2023cut,chable2019distribucion, maioli2020timber, bastos2022biodiversity}. In this way, future models based on forest spatial properties could be more realistic.

Tropical forests have high levels of biodiversity that are affected by human activities such as logging, fuel-wood collection, and burning \cite{zhang2023logging}. The canopy gaps play a central role in forest dynamics, allowing sunlight to reach the forest floor, providing seedlings, and acting like hubs of biological activities \cite{atkins2022power, zhang2023logging}. This last point has particular relevance, since the geometrical properties related to gap connectivity might have non-trivial consequences for dispersal or colonization strategies of animals and plants within the understory or close to the forest floor \cite{sole2005gap, forget1997dynamics}. These gaps are a ubiquitous feature of tree canopies; they are the hallmark of tree regeneration, death and fall, as well anthropic perturbation \cite{zhang2023logging, rondon2012effects, denslow1980gap,scheuring1994application}. In particular, sunlight reaching the forest floor is related to mechanisms for seed dispersal and seedling establishment \cite{denslow1980gap, sole2005gap}, and it has also been suggested that low-canopy gap dynamics are a critical self-organized process \cite{bak1987self, sole1995rainforests}. 

\begin{figure*}[htbp]
    \centering
    \footnotesize
    \includegraphics[width=0.9\textwidth]{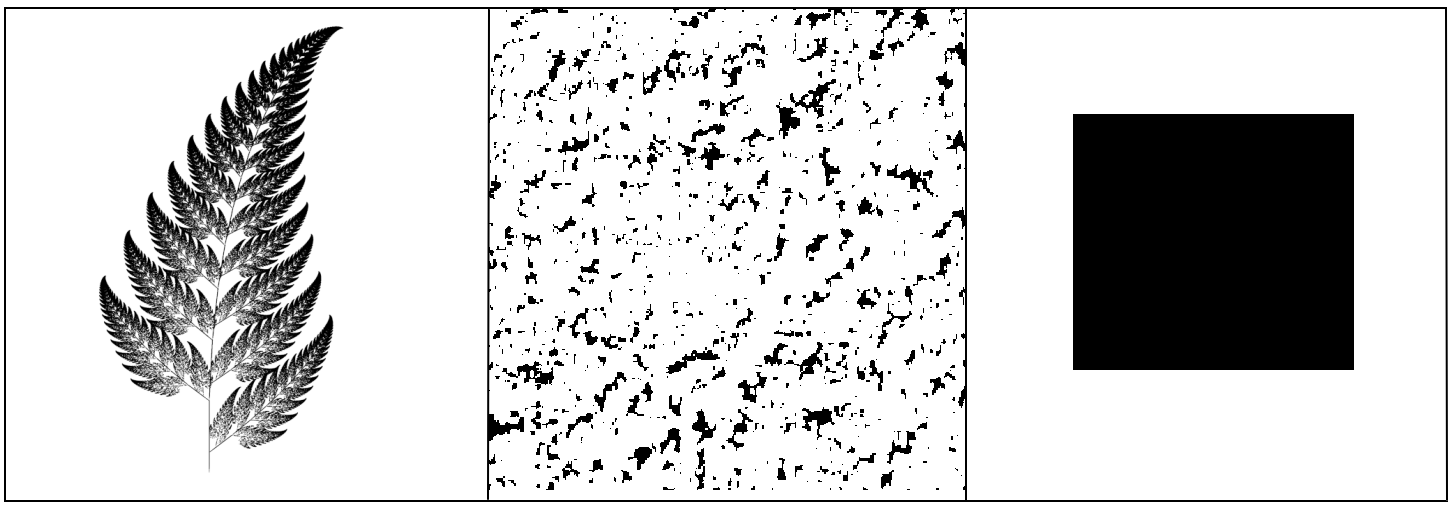}
    \caption{(Left) The Barnsley fern \cite{barnsley1993fractals}, an example of a fractal generated by an Iterated Function System (IFS). In this image, black pixels correspond to the fractal object/structure (the set $F_1$) and the mass of white pixels is the complementary set (set $F_2=F_1^C$). (Center) A binarized aerial image of a tropical forest, where black pixels are the gaps and shadows (the set $F_1$) and the white pixels are the forest coverage (the complementary set (set $F_2=F_1^C$); see Figure \ref{fig:binarizacion} for the details. (Right) A solid square that is not a fractal and that will be useful for testing the method discussed below.}
    \label{fig:helecho}
\end{figure*}

One of the most common techniques for characterizing the spatial structure in the 2D plane ($\mathbb{R}^2, d=2$) involves measuring its capacity dimension using the box-counting method.  
Figure \ref{fig:helecho} shows a classic example of a fractal object (the Barnsley fern). To measure its fractal dimension, a grid of boxes of size $r < L$ (where $L$ is the image size) is defined, and the number of boxes $N(r)$ required to cover the object (the fractal set $F_1$) is counted. 
The process is repeated by successively reducing the value of $r$. The dimension $D_f$ is obtained from the scaling law $N(r) \sim r^{-D_f}$. In the limit, we have the well-known equation:

\begin{equation}
D_f = \lim_{r \to 0} \frac{\log N(r)}{\log (1/r)}. 
\end{equation}

 In practice, the dimension is obtained by performing a linear fit of the equation $\log N(r) = D_f \log (1/r)$. For a fractal in 2D, the value falls within the range $0 < D_f < 2$.
In this context, mathematical fractals, such as the Barnsley fern (Figure \ref{fig:helecho}), 2D Sierpinski's carpet and triangle, the 3D Menger sponge, or Koch's curve, have historically been used to simulate or generate structures capable of modeling the geometry of natural media \cite{dathe2005relationship, le2021fractal}. 

\begin{figure*}[htbp]
    \centering
    \footnotesize
    \includegraphics[width=1.0\textwidth]{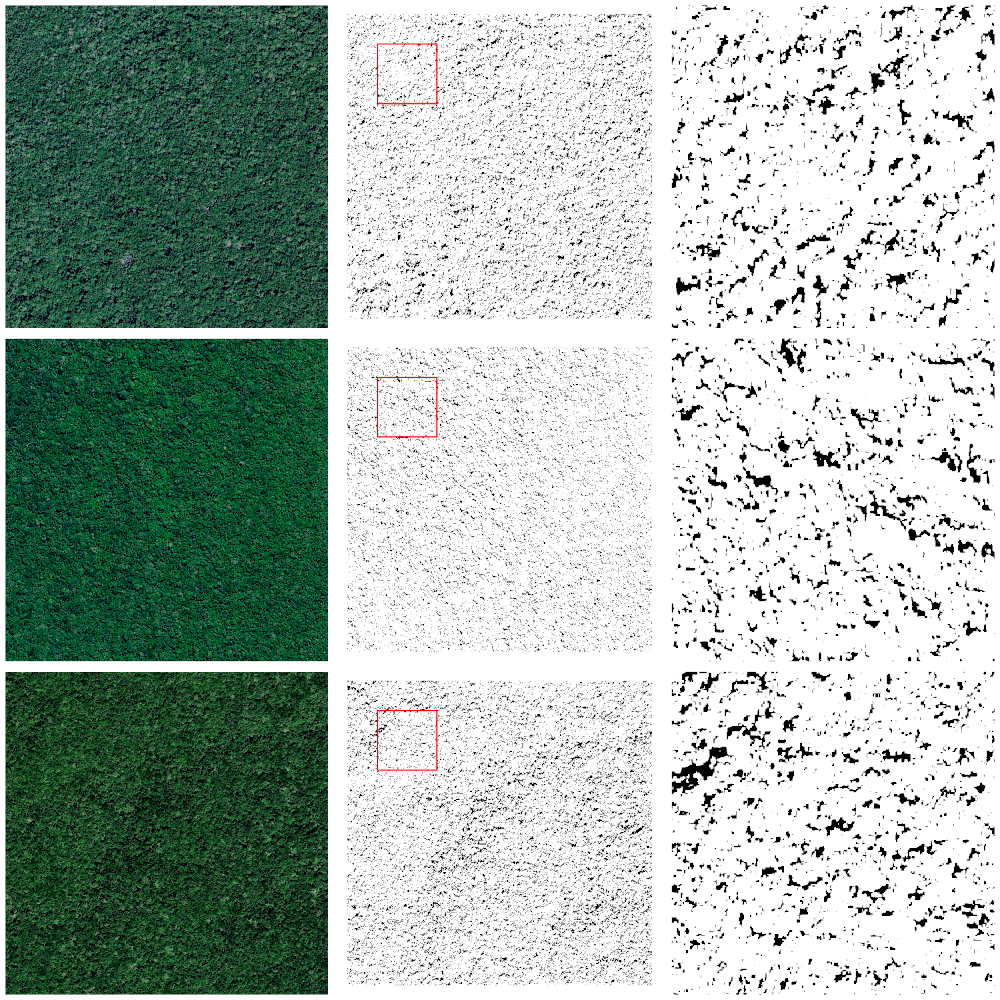}
    \caption{(\textbf{Top row}) Images of forest remnants in Laguna de Términos, Mexico (Coordinates: 18°28'20.47"N 91°46'06.77"W). (\textbf{Middle row}) Images of forest remnants in Búzios (APA Pau Brasil), Brazil (Coordinates: 22°48'16.75"S 41°57'12.14"W). (\textbf{Bottom row}) Images of forest remnants in Calakmul Biosphere Reserve, Mexico (Coordinates: 18°23'38.80"N 89°49'49.38"W). (\textbf{Left}) Column shows the RGB images obtained using QGIS v4.2.3, with a resolution of $2048 \times 2048$ pixels, in an area of $360,000$ m² ($600 \text{ m} \times 600 \text{ m}$), that is, $36$ 1-ha plots. (\textbf{Center}) Column shows the binarized images using an empirical threshold based on the histogram of the green channel. Black pixels correspond to areas of low-canopy gaps and some shadows (set $F_1$). White pixels denote the continuous vegetation matrix (set $F_2$). (\textbf{Right}) Column displays a magnified view (zoom) of a region of $400 \times 400$ px highlighted by the (red) square in the central images, providing a detailed visualization of the gap geometry across two scales and regions. Satellite imagery from Landsat (Public Domain license) and ESA/EU Copernicus (under CC BY-SA or similar EU open data policy). }
    \label{fig:binarizacion}
\end{figure*}

A less studied problem is to measure the geometrical properties of complementary sets ($F_2$) (see Figure \ref{fig:helecho}). Mainly because it is known that its box-counting dimension tends to the Euclidean dimension \cite{dathe2005relationship, tricot1986geometry}, which is trivial, but the interface of this set to the fractal set ($F_1$) may be, indeed, fractal. Then, in an ecological context, it is also possible to measure the complexity of the forest coverage itself. This problem has been primarily addressed in the study of solid surfaces, such as soils and rocks, which contain voids: the solid matrix may be considered the complementary set, while the empty spaces (the pores) may be the fractal set \cite{dathe2005relationship}.


The frequency distribution of gap sizes has been a central topic in tropical forest ecology because it has implications for characterizing the carbon balance of forest landscapes as well as tree recruitment.  It has also been suggested that the spatial distribution of canopy gaps tends to cluster spatially more than would be expected from a random process (See Figure \ref{fig:binarizacion}) \cite{asner2005selective, yu2017effects, zhang2023logging}. To systematically explore the geometry and texture of a forest canopy matrix without incurring in mass-dependent scaling artifacts, we combine the mathematical formulation of the Pore-Solid Fractal (PSF) \cite{perrier2000generalizing, dathe2005relationship} model and the formal framework of Tricot (1986) \cite{tricot1986geometry} on the geometry of the complement of a fractal set, with multiscale lacunarity analysis, the Fractal Fragmentation and Disorder Index (FFDI) \cite{peptenatu2023new}, and continuous proximity fields derived from the Euclidean Distance Transform (EDT).  
This integrated framework overcomes the limitations of a typical fractal (and multifractal) analysis applied to the vegetation matrix, as it allows for: (1) measuring geometric complexity and, independently, the spatial disorder of the forest canopy matrix; and (2) analyzing the interface between the fractal structure (gaps) and its complement (canopy), which is often also fractal.


\section{Methodology}

In this study, we analyze mathematical fractals and 2D binary images of tropical forest canopies ($2048 \times 2048\text{ px}$, covering $600 \times 600\text{ m}^2$ at $0.293\text{ m/px}$) across three regions in Mexico and Brazil (Figure \ref{fig:binarizacion}). Specifically, we examined sites characterized by a history of significant colonial and economic exploitation driven by international demand for dyes and high-quality wood over centuries and constrasting modern ladscape pressures: Laguna de Términos or Terminos Lagoon (TL, a coastal lagoon located in the southwestern Yucatán Peninsula, in the state of Campeche, Mexico) and Calakmul Biosphere Reserve (CM, a tropical forest in Mexico), both harboring \emph{Haematoxylum} species; and Búzios (BB, a peninsula located on the Mata Atlántica coast in Rio de Janeiro, Brazil) preserving remnants of \emph{Paubrasilia echinata} \cite{ortiz2019hematoxylin, chable2019distribucion, dapson2015brazilwood, campos2023cut, maioli2020timber, rocha2007representation}. Sampling quadrants across all regions were selected with confirmed species occurrence zones (cross-validated via CONABIO \cite{vaca2020haematoxylum}, specialized literature \cite{bastos2022biodiversity, chable2019distribucion}, and GBIF \cite{catalogue_of_life_2026_paubrasilia, catalogue_of_life_2026_haematoxylum}). They were selected under a strict $100 \%$ continuous forest coverage criterion. To isolate canopy geometry from gross deforestation or early secondary regrowth, all sampled windows were verified for canopy height thresholds ($h \ge 10\text{ m}$) \cite{potapov2021mapping} and 21st-century forest cover stability (without substantial forest loss or gain between 2000 and 2025) \cite{hansen2013high}. Differences across the three study regions were first evaluated using the non-parametric global Kruskal-Wallis test. When global significance was established, pairwise {\it post-hoc} comparisons were conducted using exact Mann-Whitney U tests with Holm's sequential adjustment for multiple comparisons.

\subsection{Data acquisition and Software}
	
High-resolution spatial data across the three study regions: Terminos Lagoon (TL), Calakmul Biosphere Reserve (CM), and Búzios (BB), were acquired by integrating open-access remote-sensing repositories with Geographic Information Systems (GIS; QGIS v4.2.3).  Species occurrence coordinates for \emph{Haematoxylum campechianum} and \emph{H. calakmulense} were obtained from the Mexican Biodiversity Organism (CONABIO), whereas occurrences for \emph{Paubrasilia echinata} in Brazil were compiled from specialized literature \cite{campos2023cut, maioli2020timber} and cross-validated using the Global Biodiversity Information Facility (GBIF) database. To guarantee structural non-perturbation and 21st-century cover stability across all sampled sites, global canopy height maps \cite{potapov2021mapping} ($h \ge 10\text{ m}$) and forest cover change layers \cite{hansen2013high} (2000--2025) were processed using QGIS (v4.2.3).

High-resolution RGB satellite imagery were extracted in GeoTIFF format at $2048 \times 2048\text{ px}$ resolution, corresponding to a spatial extent of $600 \times 600\text{ m}^2$ per quadrant ($1\text{ px} \approx 0.293\text{ m}$).
Binarization was performed based on a spectral reflectance criterion and the vegetation index using the green channel histogram, and verified using visible-spectrum vegetation index such as VARI or NGRDI. In the resulting binary matrices, black pixels ($0$) correspond to non-photosynthetic zones and low-canopy gaps ($F_1$), and white pixels ($1$) correspond to photosynthetic canopy cover ($F_2$). This binarization workflow enabled the implementation --in Julia (v1.12.7)-- of box-counting algorithms to compute the capacity dimension ($D_0$), Rényi generalized dimensions ($D_1$), singularity spectra ($f(\alpha$), Peptenatu's fragmentation and disorder index (FFI,FFDI), multiscale lacunarity ($\lambda(r)$), and Tricot's exchange dimension ($d_x$) via the Euclidean Distance Transform (EDT) \cite{peptenatu2023new, dathe2005relationship}.
These tools have been implemented to study vegetation patterns, in order to explore the spatial configuration of the gaps \cite{hernandez2024power, peptenatu2023new}. 

\subsection{Mathematical framework: The Pore-Solid Fractal (PSF) Model and Complement Topology}

To analyze the complement set of binarized images of these forest canopies in México and Brazil, we use two complementary mathematical approaches: the Exchange Index ($d_x$) formulation proposed by \citeayn{tricot1986geometry} and the Pore-Solid Fractal (PSF) model originally proposed by \citeayn{perrier2000generalizing} and adapted for image analysis by \citeayn{dathe2005relationship}.
	
We assume that the two-dimensional space ($\mathbb{R}^2$, $d=2$) is divided into two disjoint phases: the primary object/structure phase representing low-canopy gaps ($F_1$; black pixels in Figure~\ref{fig:binarizacion})  and its complementary set representing the vegetation matrix ($F_2 = F_1^C$; white pixels in Figure~\ref{fig:binarizacion}), separated by a common spatial interface or boundary ($\partial F_1 = \partial F$). We apply a box-counting method to well-known mathematical fractals, for comparative purposes, and we calculate their fractal dimension  $D_0$   in a space $\mathbb{R}^d$ ($d \in \{1, 2, 3\}$). These fractals are Cantor's set, Koch's curve, Sierpinski's triangle and carpet, and the Menger's sponge. We also calculated $D_0$ of the canopy gap distribution and its complement set in Mexico and Brazil (see Table \ref{tab:table_fractales}).

\begin{table}[!ht]
    \centering
    \normalsize
    \caption{Comparative analysis of empirical capacity dimension $D_f$, complement set dimension $D_C(F_2^C)$, and theoretical limits or literature-expected ranges $D_{t}$ across classical deterministic fractals and canopy gap distributions (LT, CM, BB) via box-counting. Linear regressions for all empirical fits yielded $R^2 > 0.95$.}
    \label{tab:table_fractales}
    \begin{tabular}{lcccc}
        \toprule
        \multirow{2}{*}{\textbf{Fractal Phase} ($F_1$)} & \multicolumn{3}{c}{\textbf{Dimensions}} & \multirow{2}{*}{\textbf{$\mathbb{R}^d$-space}} \\
        \cmidrule(lr){2-4}
        & \textbf{$D_f (F_1)$} & \textbf{$D_C(F_2^C)$} & $D_t$ (Theoretical)& \\
        \midrule
        \textbf{1. Mathematical fractal} \\
        Cantor set              & $0.6288$   & $0.9999$ & $0.6309$        & $1$ \\
        Koch curve              & $1.2618$   & $1.9861$ & $1.2619$        & $2$ \\
        Sierpinski triangle     & $1.5907$   & $1.9857$ & $1.5850$        & $2$ \\
        2D Sierpinski carpet    & $1.8927$   & $1.9799$ & $1.8928$        & $2$ \\
        3D Menger sponge        & $2.6825^*$ & $2.9585$ & $2.7268$        & $3$ \\
        \midrule
        \textbf{2. Canopy gaps in tropical forests} \\
        Low-canopy gaps in TL   & $1.6886$   & $1.9976$ & $\approx1.6 - 1.82^{\dagger}$ & $2$ \\
        Low-canopy gaps in CM   & $1.8054$   & $1.9902$ & $\approx1.6 - 1.82^{\dagger}$ & $2$ \\
        Low-canopy gaps in BB   & $1.8197$   & $1.9901$ & $\approx1.6 - 1.82^{\dagger}$ & $2$ \\
        \bottomrule
        \multicolumn{5}{l}{\footnotesize $^*$Discrepancy from the theoretical limit ($D_{\text{t}} = 2.7268$) is due to finite iteration depth ($it=4$).} \\
        \multicolumn{5}{l}{\footnotesize $^{\dagger}$Expected gap percolation ranges in tropical forest canopies according to literature \citep{sole1995rainforests, sole2005gap}.}
    \end{tabular}
\end{table}

 When using box-counting on the complementary set $F_2=F_1^C$, the value obtained for the dimension $D_C$ converges asymptotically to the Euclidean dimension of the embedding space: $d=1$ for unidimensional Cantor's set, $d=2$ for 2D structures, and $d=3$ for the Menger sponge. 

 If we assume that the object phase $F_1$ possesses a fractal structure characterized by an interface fractal dimension $D$, the number of boxes of size $r$ required to cover $F_1$ within a domain of size $L$ scales as $ N_1 (r) \sim (L/r)^D$. According to the PSF model, the number of boxes $N_2 (r)$ required to cover the complementary phase $F_2$ contains a Euclidean term, related to the total mass or area fraction $\phi$, and a fractal term governed by the interface dimension $D$ \cite{dathe2005relationship, perrier2000generalizing}:

\begin{equation}
\label{eq:psf_boxes}
    N_2 (r) = \phi (L / r )^d + (1-\phi) (L / r )^D
\end{equation}

When $\phi$ is large, and given the expected $D < d$, the Euclidean term $\phi (L/r)^d$ dominates $N_2$. The exact dimension $D_C$ is obtained by applying box-counting to $N_2$, so the logarithmic derivative of $N_2$ with respect to $(1/r)$ is obtained \cite{dathe2005relationship, perrier2000generalizing}:

\begin{equation}
\label{eq:dc_derivative}
    D_C(r) = \frac{\partial \log N_2(r)}{\partial \log (1/r)} = \frac{d \cdot \phi (L/r)^d + D \cdot (1- \phi) (L/r)^D}{\phi (L/r)^d + (1-\phi) (L/r)^D}
\end{equation}

 Dividing the numerator and denominator by $(L/r)^D$, and manipulating the expression to isolate $D$, we obtain:

\begin{equation}
\label{eq:dc_isolated}
    D_C(r) = D + \frac{(d- D) \phi}{\phi + (1-\phi) (r/L)^{d-D}}
\end{equation}

 If we consider the asymptotic case ($r \ll L$, or $r/L \to 0$), and given that $D < d$ (that is, $d-D > 0$), the factor $(r / L)^{d-D} \to 0$ and finally \cite{dathe2005relationship, perrier2000generalizing}:
\begin{equation}
\label{eq:limit_proof}
    \lim_{(r/L) \to 0} D_C(r) = D + \frac{(d - D) \phi}{\phi + 0} = D + d - D = d
\end{equation}

 This mathematical derivation proves that in $\mathbb{R}^d$, the capacity dimension of the complement set $D_{C}$ asymptotically approaches $d$ due to the dominant mass contribution of the Euclidean geometric support \cite{dathe2005relationship}. A consequence of this result implies that a fractal set and its complement cannot simultaneously be pure fractals under standard box-counting  \cite{dathe2005relationship}. This theoretical collapse is confirmed by results in Table~\ref{tab:table_fractales}: the measured complement dimension $D_C$ for the Cantor set tended to $1$, whereas for the Koch curve and the Sierpinski triangle, as well as the carpet, it converges to $2$, and for the Menger sponge, it approaches $3.0$. For the empirical tropical forest canopies analyzed across LT, CM, and BB, while the canopy gap distributions ($F_1$) exhibit fractal dimensions $D_f \in [1.68, 1.82]$, their complementary vegetation matrices ($F_2$) collapse to $D_C \to 2.0$. Crucially, in all the analyzed images, the value of $\phi_{F_1}<0.2$, indicating that more than 80 \% ($\phi = \phi_{F_2}\ge 0.8$) of the spatial domain is occupied by continuous vegetation cover. This high mass fraction forces the Euclidean term to dominate the fractal term in the equation \ref{eq:psf_boxes}, completely overwhelms the fractal term, and standard box-counting is incapable of resolving differences in the texture matrix. This demonstrates the need for multifractal analysis, proximity fields, and Tricot's Exchange Index ($d_x$). 

\subsection{Multifractal analysis}

Global patterns in the distribution of gaps in tropical forests have been observed, and although the fractal dimension $D_f$ values vary, they are consistent and fall within the range $1 < D_f < 2$. Using the binary matrices associated with the image of the remaining forests in TL and BB, we calculate the capacity dimension $D_f$ of the gaps area distribution (black pixels $F_1$) and the vegetation matrix (white pixels $F_2$), and the resulting values (see Table \ref{tab:table_fractales}) are consistent with the mentioned value range \cite{sole1995rainforests, sole2005gap, urgilez2021linking, hernandez2024power}. However, while the box-counting fractal dimension is useful, tropical forests tend to have a more complex structure exhibiting high heterogeneity at different scales, a behavior that a single fractal dimension cannot capture. Forests, in this sense, are considered to be \textit{multifractal}: a non-trivial combination of fractals that coexist at different scales and, therefore, have different fractal dimensions \cite{wawrzaszek2013fractal, urgilez2021linking}. Therefore, it is crucial to extend the analysis to a multifractal formalism, so we calculate the Rényi generalized dimension spectrum $D_q$ and the multifractal or singularity spectrum $f(\alpha)$ in order to characterize the texture heterogeneity in low-canopy gaps in tropical forests in TL and BB. The general expression for the Rényi dimensions of order $q$ is \cite{urgilez2021linking}
\begin{equation}
    \label{eq:Dq}
    D_q = \lim_{\epsilon \to 0} \frac{1}{q-1} \frac{\log \left[\sum_{i=1}^{N(\epsilon)} p_i ^q\right]}{\log \epsilon}
\end{equation}
where $p_i$ is the occupation probability of the box $i$ of size $\epsilon$, $-\infty < q < \infty$ and for normalization $\sum_i p_i =1$. 
The generalized dimension $D_q$ provides useful and easy-to-interpret information for certain values. The parameter $q$ acts as a mathematical distortion filter: positive values ($q > 0$) magnify dense gap clusters, whereas negative values ($q < 0$) accentuate sparse, isolated gaps. The value $D_0$ corresponds to the capacity dimension (which coincides with $D_f=D_0$) and represents the dimension of the geometric support. The value $D_1$ corresponds to the information dimension or Shannon entropy and quantifies the degree of disorder. $D_2$ corresponds to the correlation dimension and $p_i ^2$ to the probability of finding two correlated points in a box $i$ of size $\epsilon$.
The singularity multifractal spectrum $f(\alpha)$, with scaling exponent $\alpha$ defined by $p_k \approx \epsilon _k ^\alpha$ as the divergence measure, was calculated using the mass exponent $\tau(q) = (q - 1) D_q$, the singularity spectrum is computed via the Legendre transformation \cite{urgilez2021linking}:
\begin{equation}
    \label{eq:f_alfa}
    f(\alpha) = q \alpha - (q-1) D_q
\end{equation}
where the local strength of singularity $\alpha(q)$ is given by the derivative: $\alpha(q) = \frac{d}{dq} \left[(q-1) D_q\right]$.

This spectrum can be characterized by several parameters that are useful in ecology: the amplitude $\Delta \alpha = \alpha_{max} - \alpha_{min}$ indicates the overall structural complexity; the spectral asymmetry $\Delta f =f(\alpha_{max}) - f(\alpha_{min})$ where $\Delta f < 0$ indicates the geometric dominance of high-density gap clusters ($q > 0$); and the spectrum peak $f_{max} = D_0$, with $f(\alpha(q=1)) = \alpha(q=1) = D_1$ \cite{urgilez2021linking, peptenatu2023new}. Multifractal analysis allows the identification of critical thresholds for correlating ecological processes with landscape ecology models, such as landscape fragmentation models and their effects on population and community dynamics, as well as the analysis of dispersal and spatial disturbance patterns \cite{peptenatu2023new}. 
This approach is accurate because the heterogeneity of forest or deforested patches results from the individual or combined influences of various processes operating at multiple scales. Multifractal analysis can be used to study the effects of deforestation on complex structures, resulting from diverse disturbances, including anthropic ones \cite{urgilez2021linking}. 

\subsection{Fragmentation and disorder analysis}

Deforestation has been shown to fragment the landscape and can be estimated through fractal (and multifractal) dimensions; however, these quantities do not provide information on how object fragmentation is spatially organized, which correlates with crucial ecological processes such as dispersal \cite{peptenatu2023new}. To integrate information on spatial distribution, organization, and disorder, we use the Fractal Fragmentation and Disorder Index (FFDI) proposed by \citeayn{peptenatu2023new}. The FFDI is defined by: 
\begin{equation}
    \label{eq:ffdi}
    FFDI = D_1 (1- FFI) =D_1 \left[1 - \left( D_f - D_{\text{p}} \right) \right]
\end{equation}
where 
\begin{equation}
    D_{\text{p}} = \lim_{\epsilon \to 0} \frac{\log N'(\epsilon)}{\log(1/\epsilon)}
\end{equation} 
and $N'(\epsilon)$ is the number of boxes of size $\epsilon$ needed to cover only the perimeter  (or interface $\partial F_1$) of the structure. In parallel, to cross-validate boundary geometry within the Pore-Solid Fractal (PSF) framework, we evaluated the interface dimension ($D_{\text{dathe}}$) using the combinatorial overlap relationship proposed by \citeayn{dathe2005relationship}. This formulation calculates the interface dimension ($D_{\text{dathe}}$ or $D_s$) in a combinatorial or indirect manner: it determines the number of boxes $N_s(r)$ that intersect the interface between the solid/vegetation phase ($N_m$) and the pore/gap phase ($N_p$) using the overlap relationship with the total number of boxes $N_{\max}(r)$ covering the entire domain:
\begin{equation}
    \label{eq:ns_dathe}
    N_s(r) = N_m(r) + N_p(r) - N_{\max}(r)
\end{equation} Here, both $D_{\text{p}}$ and $D_\text{dathe}$ were calculated.

The difference between the fractal dimension of the area and the dimension of the perimeter is defined as the fragmentation fractal index ($FFI= D_f - D_{\text{p}}$); values close to $0$ indicate a more fragmented structure, and values close to 1 indicate a more compact structure \cite{peptenatu2023new}. By including the Shannon entropy $D_1$ we obtain information about how the objects' fragmentation is organized in space. Therefore, FFDI values close to $2$ indicate strongly fragmented and disordered objects, while low values close to $0$ indicate a weakly disordered and compact object \cite{peptenatu2023new}.

\subsection{Lacunarity analysis}
	
Lacunarity $(\lambda)$ is a metric used to describe how forest discontinuities that separate the fractal object $F_1$ fill space across different scales. To calculate the lacunarity, the so-called sliding-box method was used to obtain an exhaustive sample of the gap size distribution \cite{urgilez2021linking}. 

A box of side $r$ is traversed pixel by pixel across the image of size $I_s$. The total number of boxes $N(L)$ for a size $r$ is defined as $N(r) = (I_s - r + 1)^2$. In each box, the mass $s$ (the number of black pixels corresponding to $F_1$) is counted, and a histogram $n(s,r)$ is generated, which is normalized to obtain the probability density $Q(s,r) = \frac{n(s,r)}{N(r)}$. The lacunarity $\lambda$ is derived from the first two moments of the distribution $Q(s,r)$: the first moment is $Z^{(1)} = \sum_s s Q(s,r)$ (mean mass $\mu(r)$), the second moment is $Z^{(2)} = \sum_s s^2 Q(s,r)$, and lacunarity is calculated as \cite{urgilez2021linking}
\begin{equation}
    \label{eq:lac}
    \lambda (r) = \frac{Z^{(2)}}{\left[Z^{(1)}\right]^2} = \frac{\sigma^2 (r)}{[\mu(r)]^2} + 1
\end{equation}
where $\sigma ^2 (r)$ is the variance of the mass (gaps) per box. In forest canopy dynamics, a high lacunarity value ($\lambda>1$) means a heterogeneous deforested structure with a wide range of gap sizes, and a low lacunarity value ($\lambda \to 1^+$) usually indicates a less deforested area with a homogeneous distribution of forest gaps or a narrowed range of gap sizes  \cite{urgilez2021linking}. Lacunarity analysis of landscape patterns also provides information on the structural complexity that forest inhabitants such as seed dispersers face when navigating heterogeneous forest matrices, as spatial variation in gap sizes creates critical percolation thresholds for movement and seed transport \citep{with1999dispersal}.

\subsection{Characterization of Complementary Space}

To explore the structural nature of the complementary set, we propose an integrated model over the continuous Euclidean Distance Transform (EDT) field.

\subsubsection*{Continuous Proximity Fields via EDT} 

Given a binarized forest canopy matrix $\mathbf{B} \in \{0, 1\}^{L \times L}$, where $L=2048$ px and $F_1$ represents low-canopy gaps (here value $0$) and $F_2 = F_1^C$ represents the continuous vegetation matrix, direct box-counting on $F_2$ fails due to non-zero mass fraction ($\phi > 0$), collapsing asymptotically to the embedding dimension ($D_C \to d=2.0$), as mentiones above \cite{tricot1986geometry}. To map the spatial structure of $F_2$ without mass-dependent scaling artifacts, we compute the Euclidean Distance Transform (EDT) over $F_2$ relative to the closest gap boundary set $\partial F_1$ (isolated in QGIS v4.2.2 using 8-neighbor connectivity). For every canopy pixel $\mathbf{x} = (x, y) \in F_2$, the distance $d(\mathbf{x})$ is defined as \cite{tricot1986geometry}:

\begin{equation}
    \begin{split}
        d(\mathbf{x}) &= \text{dist}(\mathbf{x}, \partial F_1) =\min_{\mathbf{f} \in \partial F_1} \|\mathbf{x} - \mathbf{f}\| \\
        &= \min_{\mathbf{f} \in \partial F_1} \sqrt{(x - x_f)^2 + (y - y_f)^2}
    \end{split}
\end{equation}

\begin{figure*}[htbp]
    \centering
    \footnotesize
    \includegraphics[width=1.0\textwidth]{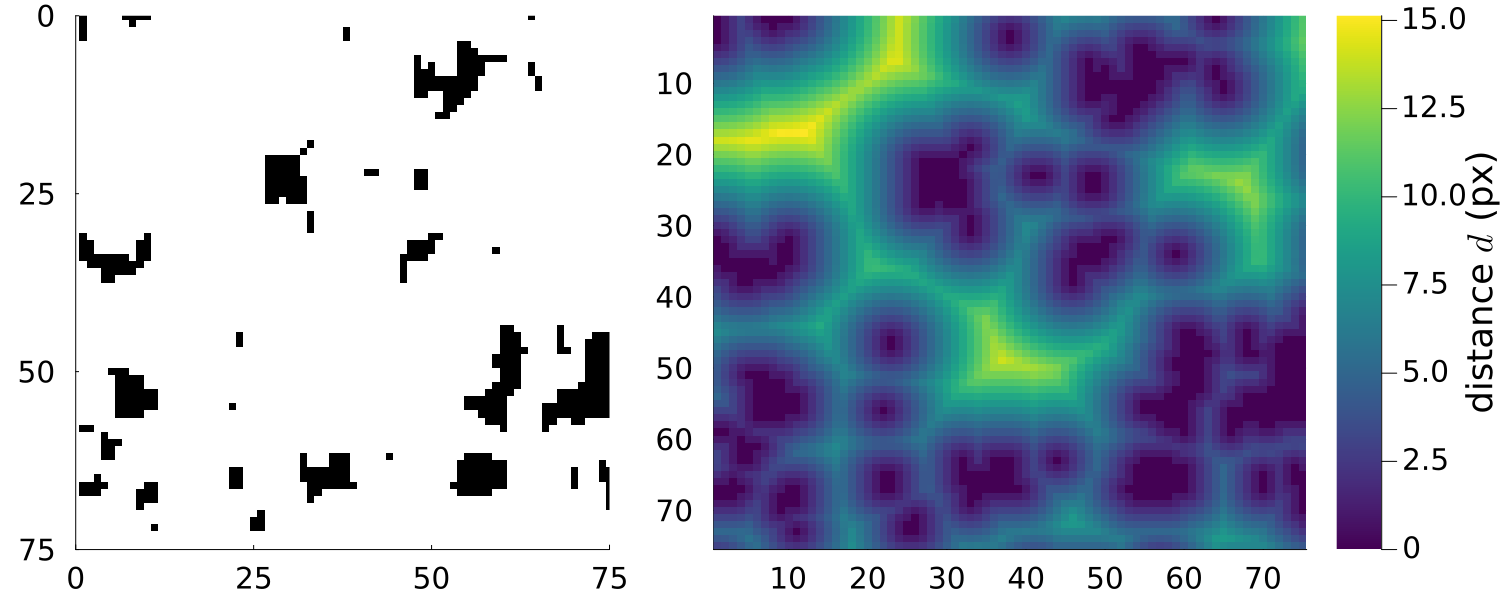}
    \caption{Proximity gap map derivated by the Euclidean Distance Transform (EDT). (\textbf{Left}) A subgrid ($75 \times 75 \text{ px}$) of the binary map from TL; (\textbf{Right}) The EDT map, in which each white pixel ($F_2$) holds the value of the Euclidean distance to the boundary ($\partial F_1$) of the nearest gap (gaps $F_1$ are at a distance of 0 from themselves). This map obtained with the use of QGIS (v4.2.2) software.}
    \label{fig:mapa_proximidad}
\end{figure*}

 The continuous value $d(\mathbf{x})$ measures physical distance to gaps, which may imply light attenuation and other forest properties such as edge-dependent predation risk. With this map (Figure \ref{fig:mapa_proximidad}), it is possible to define the area of the perimeter strip along the interface ($\partial F_1 = \partial F_2$). Figure \ref{fig:mapa_proximidad} shows an example of a subregion of the binary image (left) in TL, and its corresponding proximity map (right).

\subsubsection*{Calculation of Tricot's Exchange Index ($d_x$)}
	
To overcome the limitations of standard box-counting on continuous matrices with non-zero measure, where Euclidean volume dominance causes the capacity dimension to trivially collapse to the topological dimension ($D_C \to d$), we adopt the formal framework of \citeayn{tricot1986geometry} on the geometry of the complement of a fractal set. 
Tricot demonstrated that while a solid domain $F_2 \subset \mathbb{R}^d$ and its boundaries are non-trivially decoupled, the structural complexity of the free space or complementary matrix can be rigorously characterized via the Exchange Index or exterior dimension $d_x(F_2)$ defined as \cite{tricot1986geometry}:
\begin{equation}
\label{eq:tricot_dx}
    d_x(F_2) = 2 - \lim_{\epsilon \to 0} \frac{\ln V(\tilde{F}_2(\epsilon))}{\ln \epsilon}
\end{equation}
where $V(\tilde{F}_2(\epsilon))$ represents the $d$-dimensional volume of the boundary layer of thickness $\epsilon$ contiguous to the interface $\partial F_1$:
\begin{equation}
    \tilde{F_2}(\epsilon) = \{ \mathbf{x} \in F_2 : 0 < d(\mathbf{x}) \le \epsilon \}
\end{equation}
 This differential spatial operator acts as a perimeter-based filter that cancels the static Euclidean background. Crucially, the duality theorem establishes that $d_x(F_2)$ is mathematically identical to the Besicovitch--Taylor packing dimension ($d_{BT}$) \cite{tricot1986geometry}, providing a rigorous metric for evaluating spatial accessibility, perimeter exposure, and mass transport dynamics in highly indented complementary domains \cite{tricot1986geometry}. Since the canopy depth matrix $\mathbf{D} \in \mathbb{R}^{L \times L}$ stores the continuous-valued Euclidean distances to the nearest gap boundary, its elements are formally defined as \cite{tricot1986geometry}:
\begin{equation}
\mathbf{D}_{i,j} = d(i, j) \quad \forall i=1, \dots, L \quad \text{and} \quad j=1, \dots, L
\end{equation}
where $d(i, j)$ represents the scalar distance from pixel $(i, j)$ to the closest gap interface $\partial F_1$.
The discrete perimeter volume $V(\epsilon)$ is evaluated directly via the sum of pixels satisfying $0 < \mathbf{D}_{i,j} \le \epsilon$. The algorithmic calculation is formalized in Algorithm~\ref{alg:tricot}.

\begin{algorithm}[H]
    \caption{Calculation of Exterior Dimension ($d_x$) via Euclidean Distance Transform}
    \label{alg:tricot}
    \begin{algorithmic}[1]
        \Require Canopy depth matrix $\mathbf{D} \in \mathbb{R}^{L \times L}$, scale range $[\epsilon_{\min}, \epsilon_{\max}]$
        \Ensure Exterior dimension $d_x \in \mathbb{R}$, vectors $\ln \boldsymbol{\epsilon}$, $\ln \mathbf{V}$
        \State $\mathcal{D} \gets \{ \mathbf{D}_{i,j} \mid \mathbf{D}_{i,j} > 0.0 \}$ \Comment{Filter values of $F_2$}
        \State $\boldsymbol{\epsilon} \gets [\epsilon_{\min}, \epsilon_{\min}+1, \dots, \epsilon_{\max}]$
        \State Initialize vector $\mathbf{V}$ of size length$(\boldsymbol{\epsilon})$
        \For{$k \gets 1$ \textbf{to} length$(\boldsymbol{\epsilon})$}
        \State $\epsilon \gets \boldsymbol{\epsilon}_k$
        \State $\mathbf{V}_k \gets \text{Count}(d \le \epsilon, \, \forall d \in \mathcal{D})$ \Comment{Measure area $V(\tilde{F_2}(\epsilon))$}
        \EndFor
        \State $\mathbf{x} \gets \ln(\boldsymbol{\epsilon})$ \Comment{Logarithmic transformation}
        \State $\mathbf{y} \gets \ln(\mathbf{V})$
        \State $m \gets \frac{\text{Cov}(\mathbf{x}, \mathbf{y})}{\text{Var}(\mathbf{x})}$ \Comment{Slope fitting by OLS}
        \State $d_x \gets 2.0 - m$ \Comment{Evaluation of $d_x = D - m$}
        \State \Return $d_x$, $\mathbf{x}$, $\mathbf{y}$
    \end{algorithmic}
\end{algorithm}


\section{Results}

Table \ref{tab:table_fractales} shows the first results: the Euclidean collapse for the complementary vegetation set $F_2 = F_1^C$ across all three study regions (LT, CM, and BB) via box-counting method. On the other hand, Table \ref{tab:fractal_summary} summarizes the means and standard deviations across $N = 10$ adjacent images per site, and also shows the fractal metrics for two mathematical objects: a solid square and the 2D Sierpński carpet. The solid square represents a compact Euclidean matrix with a smooth boundary (\(D_0 = 2\), \(D_p \approx D_{\text{dathe}} \approx d_x \approx 1\)). The inclusion of this square is inspired by the well-known deforestation experiment in the Brazilian Amazon, where a square forest patch was purposely left in the middle of a large deforested area \cite{ferraz2007large}. The Sierpiński carpet represents the theoretical limit of a maximally perforated matrix with an empty interior in the mathematical limit (\(\partial F = F\)). We can observed how vegetation-gaps interface ($\partial F_1$) dimensions derived via direct perimeter box-counting ($D_{\text{p}}$) \cite{sole1995rainforests, peptenatu2023new} and the combinatorial Pore-Solid Fractal formulation ($D_{\text{dathe}}$) \citep{dathe2005relationship} consistently capture edge complexity. This implies that the interface scaling retains true fractal behavior, as the perimeter dimension $D_{\text{p}}$ and Dathe's combinatorial dimension $D_{\text{dathe}}$ remain strictly $< 2.0$ across all phases.

\begin{table*}[!ht]
    \centering
    \small
    \caption{Results of interface geometry ($\partial F_1$) for mathematical objects and the binary images. The box-counting fractal dimension of the perimeter interface ($D_{\text{p}}$ and $D_{\text{dathe}}$), the geometric support ($D_0$) and the exchange index ($d_x$) for a solid square (for comparative purposes, see Figure \ref{fig:helecho}) and across Terminos Lagoon (LT) and Calakmul (CM) in Mexico; and Búzios (BB), Brazil ($N = 10$ images per site; values expressed as $\text{mean} \pm \text{sd}$; $p < 0.006$). 
    }
    \label{tab:fractal_summary}
    \begin{tabular}{lcccc}
        \toprule
        \textbf{Study Object} & $D_{\text{p}}$ & $D_{\text{dathe}}$ & $D_0$ & $d_x$  \\
        \midrule
        \multicolumn{5}{l}{ \textbf{Mathematical Objects} } \\
        Solid square & $1.048$ & $0.982$ & $2.000$ & $0.974$ \\
        2D Sierpiński carpet & $1.892$ & $1.892$ & $1.892$ & $1.899$ \\
        \midrule
        \multicolumn{5}{l}{ \textbf{Binary Forest Images} } \\
        Terminos Lagoon (TL) & $1.765 \pm 0.012$ & $1.745 \pm 0.011$ & $1.800 \pm 0.014$ & $1.225 \pm 0.039$ \\
        Calakmul (CM) & $1.772 \pm 0.018$ & $1.751 \pm 0.017$ & $1.802 \pm 0.018$ & $1.152 \pm 0.067$ \\
        Buzios, Brazil (BB) & $1.708 \pm 0.021$ & $1.691 \pm 0.020$ & $1.718 \pm 0.025$ & $1.036 \pm 0.063$ \\
        \bottomrule
    \end{tabular}
\end{table*}

Additionally, to overcome the mass-dependent Euclidean collapse of $F_2$ and quantify the microstructural accessibility of the matrix, we deployed Tricot's Exchange Index ($d_x$) via the Euclidean Distance Transform (EDT). Crucially, $d_x$ breaks the spatial similarity between the Mexican reserves ($d_x = 1.225 \pm 0.039$ for TL vs. $1.152 \pm 0.067$ for CM; $p = 0.0140$) 
revealing a more intricately perforated canopy matrix in TL compared to the more cohesive gap clustering in CM, whereas BB approaches a smooth interface ($d_x = 1.036 \pm 0.063$). As expected for high-density canopy matrices (white pixels density $\phi \ge 0.80$), even the Rényi spectrum $D_q(F_2)$ for the complementary set $F_2$ collapses asymptotically toward the dimension of the Euclidean support ($d, \mathbb{R}^d$) (see Table 


In the Supplementary Information documents, Table 1 presents the unified quantitative summary of canopy gap geometry ($F_1$), complementary set ($F_2 = F_1^C$), boundary exchange dynamics ($d_x$), multifractal spectrum parameters, boundary interface scaling ($D_{\text{p}}$ and $D_{\text{dathe}}$), fragmentation and disorder indices ($FFI$, $FFDI$), and multiscale lacunarity across the three study regions ($N = 10$ sampling quadrants per site). Non-parametric Kruskal-Wallis test statistics ($H$) confirm that all evaluated spatial descriptors exhibit highly significant global differentiation among regions ($H \ge 10.09, p < 0.001$). This demonstrates that the structural divergence between the Yucatán Peninsula protected vegetation matrix (TL and CM) and the Atlantic Forest remnants (BB) is statistically robust. 
The monotonic decrease in the Rényi dimension spectrum ($D_0 > D_1 > D_2$), alongside the broad singularity spectrum width ($\Delta \alpha$) and negative spectral asymmetry ($\Delta f < 0$), confirms the underlying multifractal nature of canopy gaps \citep{sole1995rainforests, sole2005gap}. The values from fragmentation (\textit{FFI}) and disorder (\textit{FFDI}) are also shown. 


\section{Discussion}

The results and the integrated framework presented in this study resolve a methodological limitation in canopy geometry analysis: quantifying the structural complexity of the continuous vegetation matrix ($F_2$) without suffering from mass-dependent Euclidean scaling collapse ($D_C \to 2.0$) \citep{dathe2005relationship, tricot1986geometry}. By coupling the Pore-Solid Fractal (PSF) model with continuous Euclidean Distance Transform (EDT) proximity fields, multiscale lacunarity, and the Fractal Fragmentation and Disorder Index ($FFDI$), our results demonstrate that the forest canopy matrix cannot be treated as a trivial Euclidean background, but rather as an intricately perforated spatial continuum whose boundary exchange dynamics ($d_x$) reflect distinct dynamical drivers (historical and environmental) across the Neotropics. Geographically, TL comprises flood-prone estuarine zones dominated by \emph{Haematoxylum campechianum}; CM encompasses an inland continental karst forest harboring both \emph{H. calakmulense} and \emph{H. campechianum}; and BB depicts the coastal Atlantic Forest of the Búzios Peninsula preserving \emph{Paubrasilia echinata}. Although all sampled windows satisfy a $100\%$ continuous forest coverage criterion, the Mexican reserves reflect persistent historical selective logging fingerprints within protected areas, whereas BB combines historical exploitation with modern periurban edge stress.


\subsection{Porosity, Critical Gap Percolation, and Canopy SOC Dynamics}

The capacity dimensions measured for low-canopy gaps ($F_1$) across the Mexican reserves ($D_0 = 1.800 \pm 0.014$ in TL and $1.802 \pm 0.018$ in CM) approach the theoretical gap percolation threshold ($D_c \approx 1.79$) reported for tropical rainforests evaluated below the critical canopy height ($h \le h_c \approx 13\text{ m}$) \citep{sole1995rainforests, sole2005gap}. At a porosity of $P \approx 0.154$, the canopy gap phase in TL and CM may be operating near a Self-Organized Critical (SOC) transition state in the line of conjectures regarding forest dynamics \citep{sole1995rainforests}, where natural tree-fall dynamics and historical selective logging disturbances propagate scale-free fluctuations without a characteristic length scale. 

In contrast, the Atlantic Forest remnant in Búzios (BB) exhibits a significantly lower gap fraction ($P = 0.092 \pm 0.005$) and a lower capacity dimension ($D_0 = 1.718 \pm 0.025; H = 17.84, p < 0.0001$). This reflects a more compact vegetation matrix with fewer, isolated canopy openings. According to percolation theory, landscapes operating below the critical percolation threshold impose higher spatial constraints on light-demanding understory regeneration, restricting the colonization of pioneer species and altering seedling recruitment dynamics \citep{sole2005gap, with1999dispersal}.

\subsection{Multifractal Spectrum and Structural Asymmetry}

The monotonic decrease observed across the Rényi dimension spectrum ($D_0 > D_1 > D_2$) confirms that low-canopy gaps in tropical forest remnants form complex multifractal sets \cite{urgilez2021linking}. The capacity dimension ($D_0 \approx 1.72 - 1.79$) reflects a scale-invariant spatial occupancy, while the information dimension ($D_1 \approx 1.63 - 1.71$) highlights a high degree of spatial entropy or disorder in the distribution of gaps \cite{peptenatu2023new}.

Crucially, the wide singularity spectra ($\Delta \alpha \approx 0.42 - 0.45$) alongside a persistent negative spectral asymmetry ($\Delta f < 0$) reveal the underlying structural nature of canopy degradation across all analyzed forest remnants in Mexico and Brazil, even when averaging over the $N = 10$ sampling quadrants per site. In multifractal formalism, $\Delta f < 0$ indicates that the multifractal scaling behavior is dominated by high-density gap regions ($q > 0$), meaning that the structural complexity resides predominantly in the arrangement of the dense gaps that perforate and surround the vegetation matrix \cite{sole2005gap, dathe2005relationship}. This characteristic emphasizes that natural forest degradation leaves a unique geometric signature in the complement, and this negative asymmetry persists for both regions, even when averaging the set of 10 images per site. The amplitude of the spectrum $\Delta \alpha$ is the index of the degree of multifractality. The amplitude in the TL ($\Delta \alpha = 0.4508 \pm 0.0150 $) is similar to that of the forests in BB($\Delta \alpha = 0.4192 \pm 0.0265$).  Finally, the FFI values ($\approx 0$) confirm a highly fragmented landscape, and the high values for FFDI ($>1.6$) also indicate significant spatial disorganization, with TL being slightly more disordered than BB. 

Lacunarity measures the heterogeneity of vegetation spaces between gaps, and the intercept y-values indicate a texture with a heterogeneous distribution of gap sizes at local scale. The constant negative slope confirms that the distribution is fractal across the analyzed scale range; a steeper slope suggests a more accelerated loss of heterogeneity as the observation scale increases. 

\subsection{Interface Layer Physics: Tricot's Exchange Index}

Standard box-counting on high-density canopy matrix leads to a complete loss of spatial discrimination, as the capacity dimension collapses to the embedding space  $D_0(F_2)\to 2.0$ due to Euclidean dominance \cite{dathe2005relationship, crawford1996heterogeneity}. Tricot's Exchange Index ($d_x$) overcomes this limitation by acting as a differential boundary that cancels the massive background mass, isolating the Besicovitch--Taylor packing dimension of the interface to the contiguous boundary layer \cite{tricot1986geometry}.  While $D_{\text{p}}$ measures the Hausdorff geometry of the isolated boundary line ($\partial F_1$), $d_x$ is a perimeter operator—derived from the continuous Euclidean distance transform (EDT)—that evaluates the volume of the boundary layer and the conductance of the continuous matrix ($F_2$).

The Euclidean Distance Transform (EDT) applied to the binary images allows the construction of the boundary layer and the evaluation of $d_x$, and the results can break spatial degeneration between the two Mexican reserves ($p=0.014$). Although Terminos Lagoon (TL) and Calakmul (CM) share similar porosities ($P \approx 0.15$) and monofractal gap dimensions ($D_0 \approx 1.80$), TL exhibits a significantly higher exchange dimension ($d_x = 1.225 \pm 0.039$) compared to CM ($d_x = 1.152 \pm 0.067$). Búzios, Brazil (BB) had the lowest value ($d_x = 1.036 \pm 0.063$), closely approaching a linear interface growth ($d_x \to 1.0$). While standard static metrics ($D_0, D_1, D_2, \Delta f, FFI, FFDI, P$) collapsed into a "spatial degeneracy" for the Mexican reserves ($p_{\text{Holm}} \ge 0.3526, |\delta| \le 0.26$), with both sharing the same porosity ($P \approx 0.153$), the exchange index $d_x$ was the only parameter capable of breaking this degeneracy, significantly distinguishing ($p = 0.0140$) the three regions. The effect sizes, as measured by Cliff’s $\delta$ ($\delta = 0.02$ for $P$, $\delta = -0.08$ for $D_0$), demonstrate that the overlap between the two Mexican reserves represents a genuine geometric invariance rather than a limitation of the sample size.

\subsection{Matrix Fragmentation, Spatial Disorder and Lacunarity Dynamics}

The values measured for the Fractal Fragmentation Index ($FFI \to 0$) confirmed that the distribution of gaps is not compact. Furthermore, by combining this with the information dimension—used here as part of the Fractal Fragmentation and Disorder Index ($FFDI > 1.50$; spanning $1.54 - 1.70$), the resulting values revealed not only such fragmentation but also a high degree of disorder in the spatial organization of the gaps across all analyzed regions. It was observed that the Mexican Reserves exhibited a higher degree of fragmentation and disorder (TL, $FFDI = 1.702 \pm 0.01$; CM, $FFDI=1.703\pm0.019$)  compared to Buzios Brazil (BB, $FFDI=1.643\pm0.021$), reflecting a gap structure that perforates the continuous matrix in a more complex manner. 

In heterogeneous and complex landscapes, such as tropical forests with scale-free gap distributions, it has been shown that certain frugivorous primates (like spider monkeys in the Yucatán Peninsula, relatively close to Calakmul) rely on mental maps and cognitive optimization criteria related to the heterogeneous distribution of resources and energy expenditure \cite{boyer2006scale, ramos2004levy}. As they interact with this geometric complexity, deterministic movement patterns converge toward scale-free patterns; this, in turn, allows seed deposition to leave a geometric "foodprint" of the resulting seedlings, creating a positive feedback loop that reinforces these scale-free structures. If spatial disorder ($FFDI$) and perimeter exposure ($d_x$) increase (due to extensive canopy perforation), individuals may be compelled to increase the tortuosity of their movement paths to maintain success in resource optimization and seed dispersal across forest fragments \cite{forget1997dynamics, sole2005gap, with1999dispersal}.

Lacunarity provides a detailed characterization of the texture of the vegetation spaces interspersed between gaps. High values at the $y$-axis intercept ($\lambda(r \to 1\text{ px}) \gg 1.0$) indicate a highly heterogeneous distribution of gap sizes at local scales ($r \lesssim r_c$). A monotonic, negative slope indicates that the clustering of gaps remains invariant across observation scales. A steeper slope indicates a more rapid loss of spatial variance as the scale increases, providing a measure of the structural challenges faced by dispersing animals when moving through landscapes with a canopy that is heterogeneous across multiple scales.

\subsection{Anthropogenic Footprints: Colonial Selective Logging vs. Modern Edge Stress}

The varying forest canopy textures observed across the three regions are linked to their specific socio-ecological histories of exploitation and forest dynamics \cite{plasencia2025climate, chable2019distribucion, campos2023cut, dapson2015brazilwood, ortiz2019hematoxylin}. In Mexico, the Laguna de Términos (TL) and Calakmul (CM) sites retain a structural imprint from the historical selective extraction of dye-producing trees. Between the 16th and 19th centuries, colonial and post-colonial selective logging targeted mature, large-diameter specimens; this approach maximized efficiency by removing large crowns without resorting to clear-cutting the surrounding forest matrix. Given that the sampled areas consist exclusively of continuous forest cover, with no recent deforestation (2000–2025) \cite{hansen2013high, potapov2021mapping}, the high level of complexity and spatial disorder observed reflects the long-term structural legacy of this historical selective logging \cite{asner2005selective}.

In contrast, the Atlantic Forest in Búzios (BB), which also experienced historical exploitation for Brazilwood, is currently under intense anthropogenic pressure due to edge-effect stress in coastal areas resulting from human settlements \cite{bastos2022biodiversity}. This dual pressure may account for the simplification (or "smoothing") of the boundaries between the forest canopy and gaps, a phenomenon captured by the exchange index ($d_x \to 1.0$) and an overall decline in landscape metrics, which compounds the degradation already caused by the historical loss of forest cover \cite{maioli2020timber}.


\section{Conclusions}

Structural analysis of forest remnants in Mexico and Brazil establishes a geometric signature of geometrical complexity. Results show that, besides the geographic and taxonomic differences, both ecosystems converge to spatial patterns characterized by critical fragmentation and multifractal disorder. This study also empirically demonstrates that the fractal set of gaps ($F_1$) and its complement (canopy matrix $F_2$) cannot simultaneously behave as pure fractals under the standard Hausdorff measure ($D_0$). Consequently, separating the interface between two phases: the gaps (open spaces or pores) and its complementary matrix allows a more rigorous spatial characterization. While the direct box-counting over the vegetation mass converges asymptotically toward the Euclidean dimension ($d=2.0$), the dimensions of the interface $D_{\text{p}}$ and $D_{\text{dathe}}$ remain strictly fractal. 

For the remnants, negative asymmetry ($\Delta f$) implies that structural complexity lies in how densely "perforate" the vegetation matrix. The Fractal Fragmentation and Disorder Index  $FFDI>1.5$ indicates that both forests are in a state of high spatial disorder and severe fragmentation. These high values may have implications for dispersal success, since quantifying the configuration of gaps allows us to infer the geometric barriers that fragmentation imposes on dispersal agents with critical consequences for forest regeneration \cite{forget1997dynamics, with1999dispersal, sole2005gap}. Lacunarity complements the view by measuring the variability of gap distribution through the vegetation matrix. The constant negative slopes confirm statistical self-similarity at multiple scales, while the higher initial value in forests ($\lambda(L_{min}) \approx 5-9 > 1$) indicates greater textural heterogeneity at the micro scale ($r \to 1$ px).
This suggests (in terms of conjectures) that these forests may be operating near a self-organized critical (SOC) state, where disturbances, such as the fall of a tree naturally or due to logging, propagate without a characteristic scale (scale-free), generating power laws that were detected by multifractal, fragmentation, disorder, and lacunarity analyses \cite{sole1995rainforests, sole2005gap, bak1987self}.
	
In this work, we presented an integrated framework to characterize the complementary set of canopy gaps in tropical forest landscapes without incurring Euclidean mass scaling artifacts. Our findings establish that:

\begin{enumerate}
    \item The vegetation matrix cannot be treated as a simple Euclidean background; its structural complexity is governed by the scale-invariant interface ($\partial F_1$) described by the Pore-Solid Fractal (PSF) model, and the interface  remains strictly fractal. The fundamental results of this study empirically demonstrate that a fractal set ($F_1$) and its complement ($F_2$) cannot simultaneously be pure fractals under the standard Hausdorff measure ($D_f$). Therefore, decoupling the interface between the fractal phase and the complement allows for better characterization; unlike the vegetation mass (whose dimension collapses to $2$), the dimension of the interface $D_{\text{p}}$ and $D_\text{dathe}$ remains strictly fractal and invariant across phases.
    
    \item Tropical forest remnants in Mexico and Brazil exhibit a negative multifractal asymmetry ($\Delta f < 0$), demonstrating that structural disorder resides in the perforation pattern of the canopy gaps and in the way they perforate the vegetation matrix (the complement fractal set).  Furthermore, the geometric signature of negative asymmetry ($\Delta f <0$) indicates that variability and heterogeneity are dominated by regions of low vegetation density: the complexity lies not in the complementary matrix itself, but in the way it is perforated by gaps. High lacunarity values at the microscale ($\lambda(r=1) >1$) reveal significant heterogeneity in how the vegetation matrix is perforated, with this variability observed only within a range below $r\lesssim r_c$. The negative slope for both regions indicates a loss of heterogeneity as the observation scale increases ($r \to r_c$).
    
    \item  The derived exchange index $d_x$ shows that the canopy is not a continuous, smooth mass but rather a perforated matrix featuring a complex network of openings (gaps), where almost any vegetation pixel (fractal phase $F_1$) is located in close proximity to a gap pixel (complement phase $F_2$ and its interface $\partial F$) \cite{tricot1986geometry}. The metric that significantly distinguished the three regions, including the two located within Mexico ($d_x = 1.225$ in TL vs. $d_x=1.152$ in CM; $p = 0.0140$), was the exchange index $d_x$. This index is not a standard fractal dimension; rather than reflecting the distribution of static mass or the Euclidean area of the complement, it functions as an interface operator that quantifies the interfacial conductance and geometric capacity for dynamic flux between the continuous canopy matrix and the interface with the canopy gaps \cite{tricot1986geometry}. The higher values observed in Mexico, in contrast to Brazil ($d_x = 1.036$), indicate a greater ease for matter, energy, or agents to flow, diffuse, and be exchanged from the vegetation matrix ($F_2$) toward the interface ($\partial F_1$) and the gaps ($F_1$). This provides dispersal agents with greater spatial accessibility and a higher capacity for exchange between the canopy interior and the network of gaps.

\end{enumerate}

The $D_{\text{p}}$, $d_x$, and FFDI, and their results in Mexico and Brazil, show how landscape fragmentation left a geometric footprint that could be captured by this geometric approach. 
It can be assumed that the effects of disturbances (natural or anthropogenic) will develop on multiple space-time scales, so multifractal, fragmentation, disorder, and lacunarity analyses can contribute to this knowledge to propose and implement conservation and rehabilitation programs necessary to maintain the integrity of ecosystems \cite{rondon2012effects,gatti2018modelling,peptenatu2023new,romero2025arrecifes}.



\section*{Funding}

This research was supported by UNAM-SECIHTI. S.M.-V. acknowledges a doctoral fellowship from SECIHTI, Mexico.

\section*{Author Contributions}

O.M. conceived the study, and S.M.-V. designed the mathematical framework, executed the spatial and statistical analysis in Julia, and wrote the manuscript. Both authors approved the final version.

\section*{Conflicts of interest}

The authors declare no competing financial or personal interests.

\section*{Use of AI}

Artificial intelligence was not used
 
\newpage 
\printbibliography

\end{document}


\maketitle
	
	This Supplementary Information document contains the complete quantitative summary for all metrics studied. See Table \ref{tab:fractal_summary_complete} of all spatial, fractal, multifractal, lacunarity, and boundary layer metrics evaluated across the three study regions: Laguna de Términos (LT, Mexico), Calakmul (CM, Mexico), and Búzios (BB, Brazil).
	
	\begin{table*}[!ht]
		\centering
		\footnotesize
		\caption{Results of comparing canopy gap geometry ($F_1$), core complementary canopy matrix parameters ($F_2 = F_1^C$), boundary exchange dynamics ($d_x$), and multiscale lacunarity parameters ($\Lambda(r)$) across Terminos Lagoon (LT, Mexico), Calakmul (CM, Mexico), and Búzios (BB, Brazil) ($N = 10$ images per site; values expressed as $\text{Mean} \pm \text{SD}$). Non-parametric Kruskal-Wallis (K-W) test statistics ($H$) confirm significant global differentiation between the Yucatán Peninsula reserves and the Atlantic Forest remnants ($p < 0.006$).}
		\label{tab:fractal_summary_complete}
		\begin{tabular}{lcccc}
			\toprule
			\textbf{Metric / Parameter} & \textbf{LT (Mexico)} & \textbf{CM (Mexico)} & \textbf{BB (Brazil)} & \textbf{K-W ($H$)}  \\
			\midrule
			\multicolumn{5}{l}{\textit{\textbf{1. Canopy Gap Phase ($F_1$)}}} \\
			Porosity ($P$)                  & $0.153 \pm 0.008$   & $0.154 \pm 0.011$   & $0.092 \pm 0.005$   & $18.98$ \\
			Capacity dimension ($D_0$)       & $1.800 \pm 0.014$   & $1.802 \pm 0.018$   & $1.718 \pm 0.025$   & $17.84$ \\
			Information entropy ($D_1$)      & $1.746 \pm 0.015$   & $1.750 \pm 0.022$   & $1.662 \pm 0.028$   & $17.86$ \\
			Correlation dimension ($D_2$)    & $1.715 \pm 0.016$   & $1.719 \pm 0.024$   & $1.627 \pm 0.027$   & $18.24$ \\
			Spectrum width ($\Delta\alpha$)  & $0.451 \pm 0.015$   & $0.446 \pm 0.015$   & $0.419 \pm 0.027$   & $18.33$  \\
			Spectrum asymmetry ($\Delta f$)  & $-0.108 \pm 0.021$  & $-0.108 \pm 0.027$  & $-0.060 \pm 0.023$  & $17.72$  \\
			Fragmentation index ($\text{FFI}$)       & $0.025 \pm 0.004$   & $0.024 \pm 0.004$   & $0.013 \pm 0.004$   & $15.52$ \\
			Disorder index ($\text{FFDI}$)           & $1.702 \pm 0.010$   & $1.703 \pm 0.019$   & $1.643 \pm 0.021$   & $17.93$  \\
			\midrule
			\multicolumn{5}{l}{\textit{\textbf{2. Complementary Canopy Matrix Phase ($F_2 = F_1^C$) and Boundary Dynamics}}} \\
			Capacity dimension $D_0(F_2)$    & $1.993 \pm 0.002$   & $1.994 \pm 0.002$   & $1.998 \pm 0.001$   & $18.15$  \\
			Spectrum width $\Delta\alpha(F_2)$& $0.283 \pm 0.041$   & $0.276 \pm 0.027$   & $0.160 \pm 0.036$   & $19.31$\\
			Disorder index $\text{FFDI}(F_2)$& $1.643 \pm 0.018$   & $1.645 \pm 0.033$   & $1.541 \pm 0.035$   & $19.20$  \\
			Perimeter dimension ($D_{\text{perim}}$) & $1.765 \pm 0.012$ & $1.772 \pm 0.018$ & $1.708 \pm 0.021$ & $17.90$ \\
			Dathe dimension ($D_{\text{dathe}}$)     & $1.745 \pm 0.011$ & $1.751 \pm 0.017$ & $1.691 \pm 0.020$ & $17.90$  \\
			Tricot Exchange index ($d_x$)    & $1.225 \pm 0.039$   & $1.152 \pm 0.067$   & $1.036 \pm 0.063$   & $18.91$  \\
			\midrule
			\multicolumn{5}{l}{\textit{\textbf{3. Multiscale Lacunarity Parameters ($\Lambda(r) = a r^S$)}}} \\
			Microscale lacunarity $\Lambda(r=1)$ & $5.501 \pm 0.722$ & $5.558 \pm 0.901$   & $9.462 \pm 1.986$   & $18.97$  \\
			Scaling slope ($S$)               & $-0.514 \pm 0.036$  & $-0.528 \pm 0.041$  & $-0.678 \pm 0.055$  & $19.61$ \\
			Determination coefficient ($R^2$) & $0.9946 \pm 0.0003$ & $0.9948 \pm 0.0011$ & $0.9918 \pm 0.0016$ & $14.28$  \\
			Prefactor ($a$)                   & $8.447 \pm 1.265$   & $8.688 \pm 1.755$   & $16.133 \pm 3.749$  & $18.98$  \\
			Critical crossover scale $r_c$ (px) & $138.5 \pm 68.6$   & $230.0 \pm 83.7$    & $222.0 \pm 112.7$   & $10.09$ \\
			\bottomrule
		\end{tabular}
	\end{table*}
	
\begin{figure*}[htbp]
		\centering
		\small
		\includegraphics[width=1.0\textwidth]{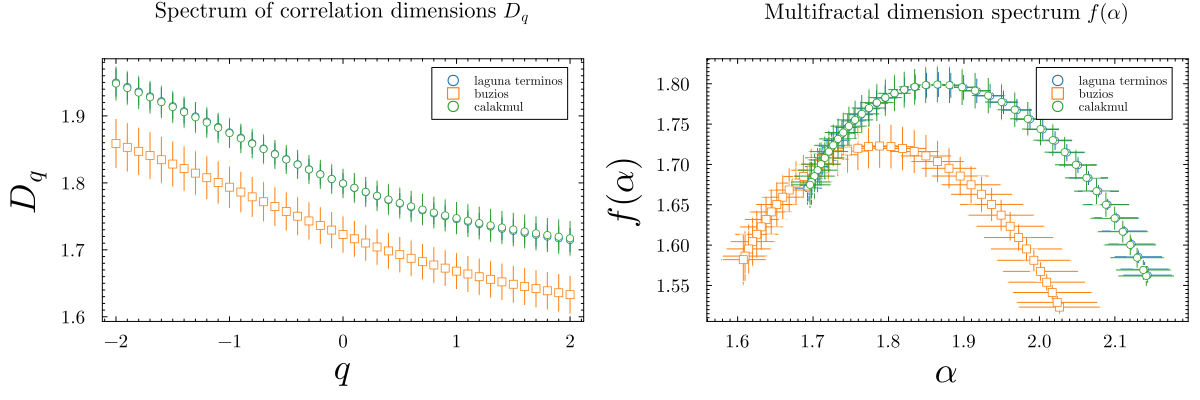}
		\caption{Singularity $D_q$ and multifractal $f(\alpha)$ spectrum of canopy gaps across the three study regions. (Left) Spectrum of generalized correlation dimensions $D_q$ as a function of moment order $q \in [-2, 2]$. (Right) Multifractal singularity spectrum $f(\alpha)$ versus Hölder exponent $\alpha$. Note the near-perfect overlap between the two Mexican reserves (Laguna de Términos, blue circles; Calakmul, green circles), illustrating static scaling similarity under equivalent canopy gaps area ($D_0 \approx 1.80$). Búzios (orange squares) exhibits a lower capacity dimension ($D_0 \approx 1.73$) driven by lower baseline porosity ($P<0.1$). Error bars represent standard errors across $N=10$ spatial quadrants per region.}
		\label{fig:Dq_comparativa}
	\end{figure*}

	\newpage
	Figure \ref{fig:Dq_comparativa} for Renyi's spectrum $D_q$ and the singularity spectrum $f(\alpha)$. Multifractal spectral analysis of the canopy gap phase revealed a monotonic decrease in generalized dimensions $D_q$ across $q \in [-2, 2]$ and a characteristic parabolic continuum in the singularity spectra $f(\alpha)$ across all sites (Fig. \ref{fig:Dq_comparativa}). Notably, the spectra for Laguna de Términos and Calakmul exhibited near-perfect graphic overlap across the entire range of moment orders $q$, sharing identical capacity dimensions ($D_0 \approx 1.80$), entropy dimensions ($D_1 \approx 1.75$), and spectral widths ($\Delta\alpha \approx 0.45$). This spectral invariance graphically confirms the static scaling similarity between the two Yucatán Peninsula reserves when evaluated via conventional area-based box-counting algorithms. In contrast, the Atlantic Forest remnant (Búzios) displayed a downward-shifted spectrum ($D_0 \approx 1.73, \Delta\alpha \approx 0.42$), reflecting its lower baseline gap fraction ($P \approx 0.092$). These spectral profiles demonstrate that traditional multifractal descriptors are constrained by global gap area coverage, necessitating differential boundary operators to resolve micro-structural perimeter differences.

